\pdfoutput=1
\documentclass[letterpaper]{article}
\usepackage{spconf}
\usepackage{cite}
\usepackage{graphicx}
\usepackage{amsmath}
\usepackage{url}
\usepackage{microtype}
\usepackage{stfloats}

\mathchardef\UrlBigBreakPenalty=10000

\title{RemoteRF: System Architecture of a Globally\\Distributed Wireless Testbed}

\name{Ethan Y.~Ge and Ian P.~Roberts\thanks{This work has been supported by UCLA's Teaching and Learning Center through its Educational Innovation Grants program. E.~Y.~Ge was also supported by the Internet Research Initiative prize. The authors thank Hanju Yoo and Dominic Olson for their contributions to the platform.}}
\address{Department of Electrical and Computer Engineering\\University of California, Los Angeles, CA, USA}

\begin{document}
\ninept
\maketitle

\begin{abstract}
Shared wireless testbeds broaden access to costly software-defined radios, phased arrays, and radars, yet existing platforms typically confine user code to remote virtual machines and remain difficult for individual labs to deploy or link across institutions.
In this paper, we present the system architecture and evaluation of \mbox{RemoteRF}, an open-source platform that lets users reserve and control networked hardware from local Python scripts without installing device drivers.
Schema-driven wrappers on servers and hosts route only device commands as remote procedure calls (RPCs), letting labs add new hardware without client updates while enforcing reservations, user-group permissions, and device lockouts centrally.
To go beyond simple single-call RPCs, RemoteRF adds remote handle mirroring for stateful streaming drivers, server-side wrappers for latency-sensitive loops, and supervised lifecycles for long-running background processes such as full-stack 5G networks.
Evaluations on UCLA's deployment of over 30 devices---with over 8,000 reservations and 5,000 hours of use to date---and an international link over RemoteRF Global demonstrate sub-15~ms on-campus control, a 34\% transpacific latency reduction via direct links over relaying, and near-constant server latency across multiple concurrent radios.
\end{abstract}

\begin{figure*}[!b]
    \centering
    \includegraphics[width=\linewidth]{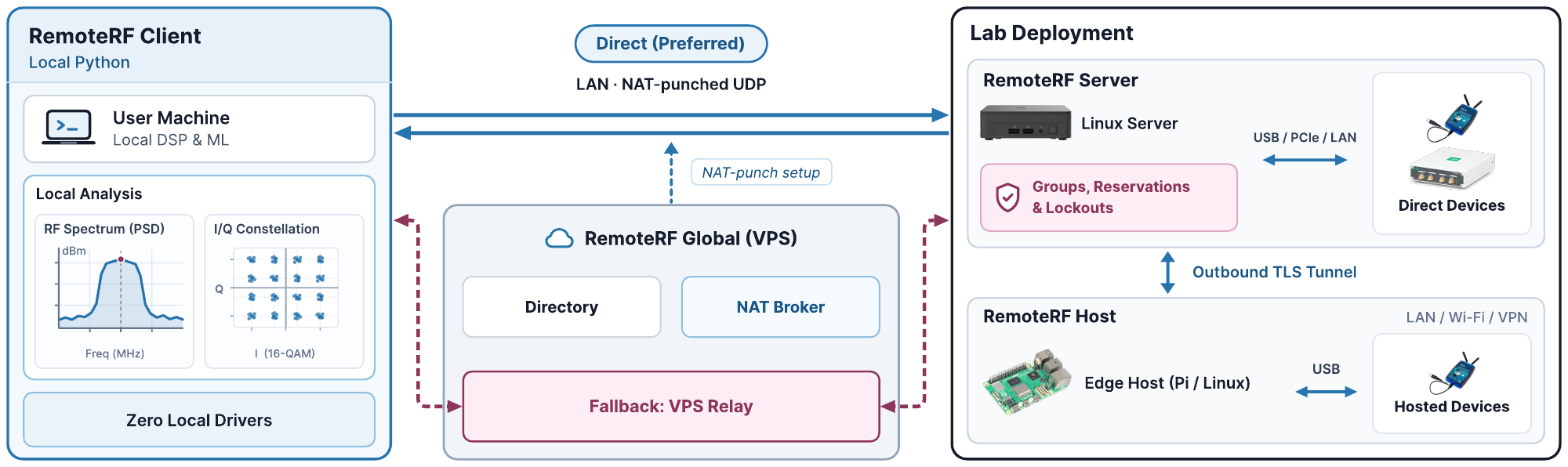}
    \caption{Overview of the RemoteRF architecture. Users run local Python workflows without installing device drivers, preferring direct links that bypass the RemoteRF Global virtual private server (VPS) and falling back to the VPS relay only when firewalls block direct connections.}
    \label{fig:remoterf_system_overview}
\end{figure*}

\section{Introduction}

Cloud computing and containerization have made software easy to package, isolate, and run on shared remote machines on demand.
Experimental wireless research and education, however, depend on actual hardware---software-defined radios (SDRs), phased arrays, and radars---operating over the air in real propagation environments.
This makes sharing wireless platforms challenging, as mechanisms are needed to schedule exclusive access, manage permissions, and enforce spectrum regulations.

\begin{figure*}[!t]
\centering
\includegraphics[width=\linewidth]{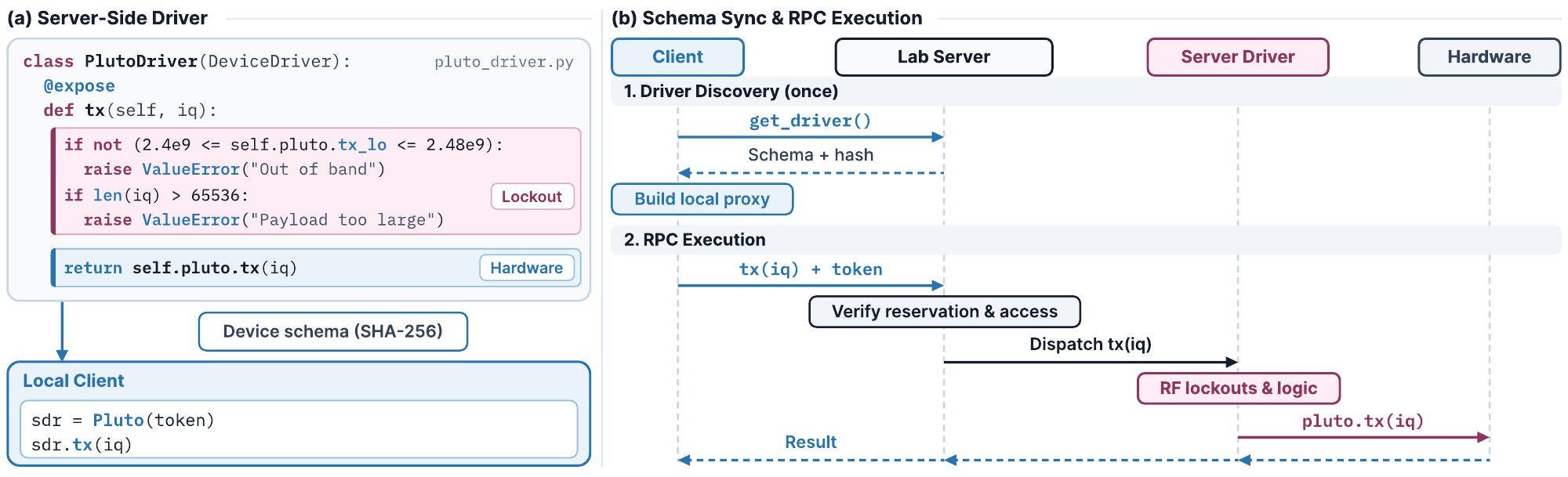}
\caption{Schema-driven driver and RPC execution flow. (a)~A server-side driver class runs custom Python RF and payload lockouts ahead of native hardware calls and publishes a SHA-256-verified device schema. (b)~Clients fetch the schema once via \texttt{get\_driver()} to build a local proxy, then send token-bearing calls such as \texttt{sdr.tx(iq)} through reservation checks, lockouts, and hardware execution.}
\label{fig:rpc-flow}
\end{figure*}

Existing approaches to remote radio access either require users to run code on remote machines or leave networked hardware without scheduling or safeguards.
Shared wireless testbeds such as POWDER~\cite{breen2020powder}, COSMOS~\cite{raychaudhuri2020challenge}, AERPAW~\cite{marojevic2020advanced}, Colosseum~\cite{bonati2021colosseum}, ORBIT~\cite{raychaudhuri2005overview}, and RHLab~\cite{inonan2023rhlab} provide scheduled multi-user access, but require users to develop and run code inside remote virtual machines, containers, or SSH sessions on the testbed itself.
Executing code remotely separates users from their local tools and compute resources, adding friction to code development, debugging, data transfer, and local machine learning workflows.
Furthermore, these platforms rely on dedicated infrastructure or fixed-site setups that make it difficult for individual laboratories to integrate custom hardware, enforce site-specific radio frequency (RF) safeguards, or link deployments across institutions.
On the other hand, low-level device transports such as SoapyRemote~\cite{soapyremote} and networked IIO~\cite{libiio} let local scripts drive a networked radio directly, yet remain tied to specific driver frameworks and lack built-in reservation scheduling, server-enforced device lockouts, and support for stateful sessions or background processes.

Rather than run user code on remote machines or expose unmanaged radios, RemoteRF~\cite{ge2026remoterf} instead brings cloud-like virtualization to shared hardware: deployment servers and hosts hold all device drivers and safeguards, while local Python scripts send only device calls as remote procedure calls (RPCs).
This paper presents its system architecture, illustrated in Fig.~\ref{fig:remoterf_system_overview}, and evaluates its end-to-end performance.
Specifically, we detail how dynamic Python driver schemas, token-gated reservations, user-group policies, and server-enforced device lockouts operate across distributed campus hosts and the RemoteRF Global network.
We further show how this architecture extends beyond basic IQ sample streaming to support stateful driver handles for Universal Software Radio Peripherals (USRPs), server-side wrappers for latency-sensitive loops, and supervised background processes such as full-stack 5G New Radio (5G~NR) networks via OpenAirInterface (OAI).
We validate these capabilities across a UCLA testbed of over 30 devices and a cross-institution link.

\section{System Architecture} \label{sec:implementation}

As shown in Fig.~\ref{fig:remoterf_system_overview}, a RemoteRF deployment consists of four components: \emph{devices} (such as SDRs, radars, and lab instruments), a Linux \emph{server} that manages accounts, reservations, and directly connected hardware, optional lightweight \emph{hosts} (e.g., Raspberry Pis) that link remote devices to the server over a network, and \emph{clients} on users' personal computers.
Users install the client via \texttt{pip} to browse and reserve devices from the command line and control them from Python.
Below, we first describe how RemoteRF executes device calls, manages reservations and device lockouts, and routes traffic locally and globally in Sections~\ref{subsec:rpc}--\ref{subsec:networking}, before extending this design to stateful USRP streams and background processes such as 5G~NR networks in Sections~\ref{subsec:usrp}--\ref{subsec:async}.

\subsection{Schema-Driven Drivers and Remote Execution} \label{subsec:rpc}

A core design goal of RemoteRF is to make networked hardware feel like a locally connected device in Python without per-platform device driver installs on user machines.
When a user runs a script, waveform generation, signal processing, plotting, and machine learning all execute on their local machine.
Only commands that touch the hardware are sent over the network to the server as RPCs, with return values passed back to the script.

\begin{figure*}[!t]
\centering
\includegraphics[width=\linewidth]{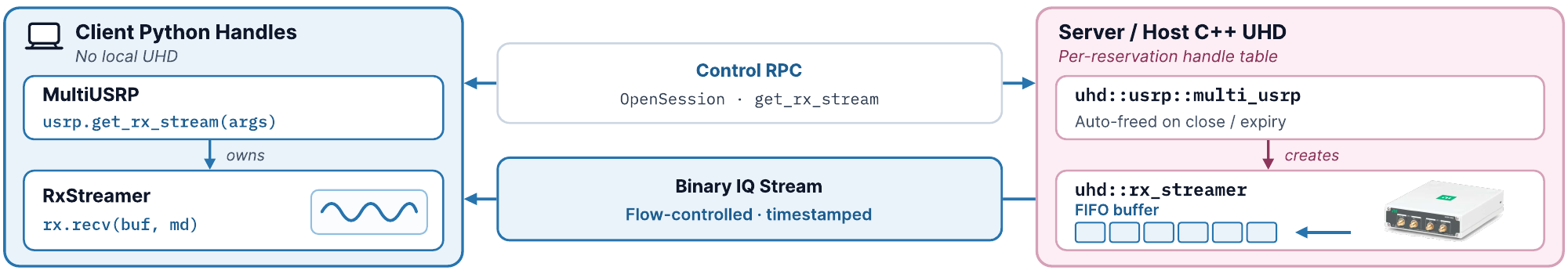}
\caption{Stateful remote handle mirroring illustrated with USRPs. Client-side Python handles (\texttt{MultiUSRP} and \texttt{RxStreamer}, with no local UHD) mirror per-reservation C++ UHD objects on the server or host, pairing control RPCs with a flow-controlled, timestamped binary IQ stream backed by a server-side first-in, first-out (FIFO) buffer.}
\label{fig:usrp-stream}
\end{figure*}

Hardcoding device-specific libraries into the client ties every user machine to hardware-specific software development kits and forces a client update whenever a laboratory adds new hardware or changes a safety rule.
RemoteRF instead keeps device libraries, such as \texttt{pyadi-iio}~\cite{pyadiiio} and the USRP Hardware Driver (UHD)~\cite{uhdmanual}, strictly on the server and hosts inside Python \texttt{DeviceDriver} classes.
Administrators expose methods to users with a decorator such as \texttt{@expose def tx(self, iq)}, as shown in Fig.~\ref{fig:rpc-flow}a, allowing ordinary Python lockout checks (such as frequency-band bounds and payload-size limits), calibration routines, or custom logic to run right before the native hardware call.
When a driver registers, the server inspects these decorated methods---recording their names, arguments, and types---to generate a JSON device schema along with its SHA-256 hash.
When a user connects to a reserved device, the client calls \texttt{get\_driver()} once in the background to fetch this schema, verifies its SHA-256 hash, and builds a matching local Python object at runtime, as shown in Fig.~\ref{fig:rpc-flow}b.
A single client package thus works across SDRs, radars, phased arrays, and switches, while adding a new instrument or updating a lockout requires only a server-side Python edit with no client updates.
Subsequent calls travel over gRPC~\cite{grpc} with the method name, arguments, and reservation token, transferring complex IQ arrays directly as raw binary data to avoid text encoding overhead.
To prevent duplicate transmissions, commands that change hardware state, such as \texttt{tx()}, are never retried automatically on network drops.

\subsection{Reservations, Access Control, and Device Lockouts} \label{subsec:access}

Supporting many students and researchers on a limited pool of hardware requires coordinating access so concurrent users do not overwrite one another's carrier frequency, gain, or transmit buffers mid-experiment.
To prevent such conflicts, RemoteRF combines scheduling and access control by tying each advance or on-demand time-slot reservation directly to an access token.
Booking a slot records a non-overlapping entry in the server's database and issues a temporary token valid only for that device and time window, which users reference in Python either directly or via a human-readable handle (e.g., \texttt{usrp@ucla}) resolved locally so only that reservation token is sent with each call.
On every RPC, the server verifies this token against the active schedule and acquires a per-device lock so commands execute sequentially without conflicting hardware state, as shown in Fig.~\ref{fig:rpc-flow}b.
When a reservation ends or is canceled, the server revokes the token, finishes any in-flight call, and resets the radio to a safe idle state---clearing transmit buffers, minimizing gain, and parking local oscillators---so consecutive users start cleanly.

Because a single deployment often serves multiple courses, research projects, and external collaborators, administrators also need a simple way to control who can reserve which devices and for how long without manually provisioning each account.
RemoteRF organizes permissions around \emph{user groups}, each defining which devices its members can see and reserve alongside limits on slot duration, concurrent bookings, and advance scheduling.
Users join a group by entering an \emph{enrollment code} through the client, either at registration or afterward, which automatically grants that group's permissions.
When a user belongs to multiple groups, the server combines their effective permissions per device, and both groups and codes can expire after a collaboration or academic term.

Client scripts can invoke only the methods exposed by server-side driver classes and never run arbitrary code or receive shell access, preventing user code from bypassing hardware safeguards on the server.
Administrators configure per-device lockouts on the server and hosts---such as allowed and denied RF bands checked across a signal's occupied bandwidth, transmit gain and sample-rate caps, and receive-only group rules---to reject out-of-bounds requests before they reach the hardware.
Driver wrappers can also interface with controllable USB hubs and Power over Ethernet switches to power down idle devices or reboot unresponsive radios.
Paired with inline attenuators and bandpass filters on transmit ports, these device lockouts protect front-end hardware, limit co-channel interference, and maintain regulatory compliance.

\subsection{Distributed Hardware and Global Connectivity} \label{subsec:networking}

In its simplest form, a RemoteRF server operates entirely on a local area network (LAN) or campus virtual private network (VPN), serving clients directly over certificate-pinned Transport Layer Security (TLS) connections.
Many wireless and sensing experiments, however, require radios placed across rooms, rooftops, outdoor sites, or mobile platforms behind network address translation (NAT) and firewalls where opening inbound ports is impractical.
To support distributed setups, lightweight hosts initiate a persistent outbound TLS tunnel to the server over LAN, Wi-Fi, or VPN, requiring no inbound firewall ports on the host.
The server still checks reservations centrally and strips external user tokens before forwarding authorized calls over the host tunnel, keeping user credentials off edge hosts.
From a user's perspective, host-attached devices behave identically to hardware connected directly to the server.

To make devices reachable over the internet without a campus VPN, administrators can connect their server to \emph{RemoteRF Global}, which runs an account directory, NAT broker, and fallback relay on a virtual private server (VPS), as shown in Fig.~\ref{fig:remoterf_system_overview}.
Each server keeps full control over its hardware, schedule, and lockouts, using user groups to keep devices private, share them in multi-institution clusters, or open select radios to the public.
Rather than route all device traffic through the VPS, clients use the NAT broker to establish a direct UDP QUIC link~\cite{iyengar2021rfc9000}---via a fixed port or NAT hole-punching~\cite{keranen2018rfc8445}---so traffic bypasses the VPS for low latency.
Only when firewalls block direct UDP does traffic fall back to the VPS relay.

\subsection{Stateful Driver Handles and Continuous Streaming} \label{subsec:usrp}

Simple request-response RPCs work well for devices controlled through standalone property reads, tuning commands, and single-buffer transfers, such as an ADALM-PLUTO (Pluto).
More complex driver libraries such as UHD~\cite{uhdmanual}, however, are built around persistent C++ objects in server memory: opening a radio returns a device session object, which in turn creates child transmit and receive streamer objects for continuous, timestamped sample transfer.
Because live C++ objects and pointers cannot cross a network, flattening such libraries into stateless RPCs forces users to abandon standard UHD syntax, loses fine-grained timing and stream control, and makes cleanup after client disconnects error-prone.

To retain standard UHD workflows remotely, RemoteRF represents live C++ objects on the server or host using lightweight \emph{remote handles}, as illustrated in Fig.~\ref{fig:usrp-stream}.
Each active reservation maintains an isolated table on the server mapping handle IDs to live objects and tracking parent--child relationships between sessions and streamers.
When a user opens a \texttt{MultiUSRP} session or requests an \texttt{RxStreamer} in Python, the server constructs the underlying C++ UHD object, records it in the reservation's table, and returns only its handle ID so the client can build a matching local proxy.
Control calls on these handles travel over a typed control channel, while \texttt{recv()} and \texttt{send()} stream timestamped IQ frames over a dedicated, flow-controlled binary stream backed by a server-side first-in, first-out (FIFO) buffer that absorbs network jitter before it reaches the radio interface.
Users can thus run standard UHD-style Python scripts without installing UHD locally; whenever a handle closes, a client disconnects, or a reservation ends, the server stops all associated child streams before freeing the underlying C++ objects automatically.

\subsection{Server-Side Wrappers and Asynchronous Processes} \label{subsec:async}

\begin{figure*}[!t]
\centering
\includegraphics[width=\linewidth]{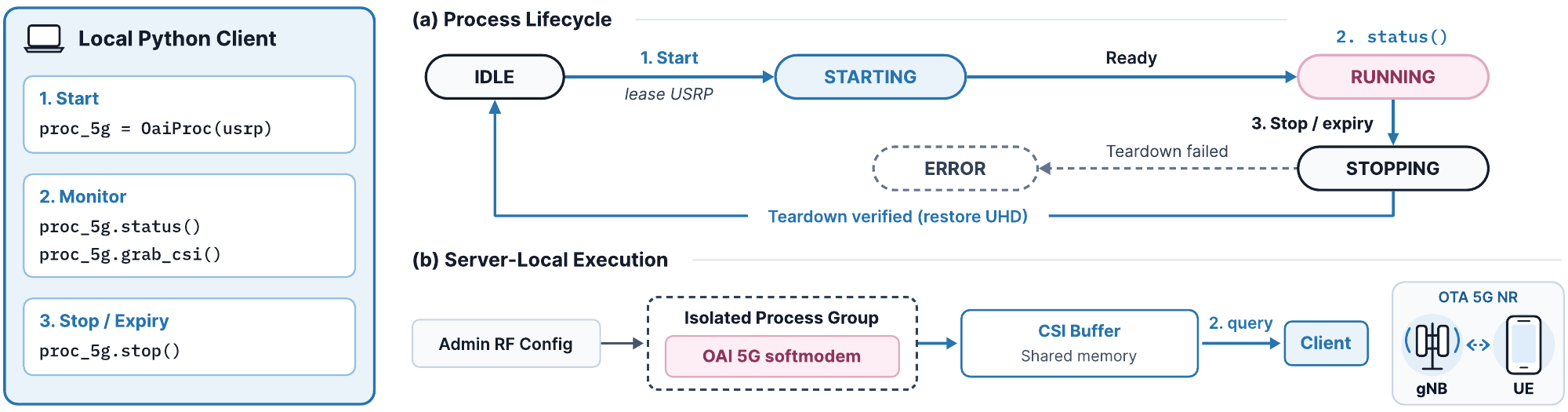}
\caption{Supervised asynchronous lifecycle for 5G~NR OpenAirInterface (OAI) on reserved USRPs. A local Python client starts, monitors (\texttt{status()}, \texttt{grab\_csi()}), and stops the session while (a)~the server verifies teardown before restoring UHD access, and (b)~an isolated process group runs the OAI softmodem under an admin-configured RF profile with a shared-memory channel state information (CSI) buffer.}
\label{fig:oai-lifecycle}
\end{figure*}

Even with continuous streaming, transferring wideband IQ data or running sub-millisecond control loops across wide-area links is fundamentally bounded by network throughput and round-trip latency.
Because RemoteRF exposes arbitrary server-side Python methods, deployments can push latency-sensitive inner loops directly onto the server or host inside custom wrappers.
Rather than transfer raw waveforms back and forth on every iteration, a single RPC can run rapid beam sweeps, multi-step hardware calibration, or feature extraction locally and return only compact summaries to the user's script---keeping tight loops beside the hardware.

A further challenge arises with long-running background software---such as full-stack 5G~NR base stations and user equipment in OAI~\cite{nikaein2014oai}---where users must start, monitor, query, and safely stop an ongoing process that takes exclusive ownership of the radio rather than block on a single RPC.
RemoteRF supports these workflows through a \emph{supervised asynchronous lifecycle} tied to the active reservation, illustrated for OAI in Fig.~\ref{fig:oai-lifecycle}.
Starting an OAI session (e.g., \texttt{OaiProc}) on a reserved USRP closes the server's UHD handle to lease the radio exclusively and launches the softmodem inside a resource-capped, isolated OS process group (Linux \texttt{cgroup~v2}) under an administrator-configured RF profile.
Once \texttt{RUNNING}, the local script issues lightweight \texttt{status()} and \texttt{grab\_csi()} RPCs to check link health and pull physical-layer channel state information (CSI) snapshots from the shared-memory buffer in Fig.~\ref{fig:oai-lifecycle}b, keeping wideband IQ processing on the server.
Upon \texttt{stop()}, process exit, or reservation expiration, the server terminates the entire process group, verifies that no child processes remain, and restores standard UHD access---entering an isolated \texttt{ERROR} state rather than returning an unverified radio to other users if cleanup fails, as shown in Fig.~\ref{fig:oai-lifecycle}a.

\section{Deployment and Evaluation} \label{sec:deployment}

\subsection{Campus Deployment and Cross-Institution Sharing} \label{subsec:ucla}

First deployed on the UCLA campus network in early 2025, the testbed has grown to over 30 devices---26 connected directly to a central Linux server and five linked via distributed hosts---including Plutos, USRPs, RTL-SDRs, and a KrakenSDR alongside millimeter-wave radar, 3D camera, GPS, and Wi-Fi/Bluetooth peripherals~\cite{ge2026remoterf}.
Across courses and research projects at UCLA, the deployment has logged over 8,000 self-service reservations by more than 250 researchers and students, totaling over 5,000 hours of use to date without manual per-session administrator intervention.
More recently, we connected the UCLA server to the newly launched RemoteRF Global network and linked it with a partner deployment at Yonsei University in Seoul, South Korea, equipped with an ADAR1000 phased array and two USRP~N210 radios.
Using these two deployments, we evaluate control latency, concurrent multi-radio scaling, continuous USRP streaming, and 5G~NR OAI operation across direct and VPS-relayed paths.

\subsection{Network Latency and Multi-Device Scaling} \label{subsec:latency}

\begin{figure*}[!t]
\centering
\includegraphics[width=\linewidth]{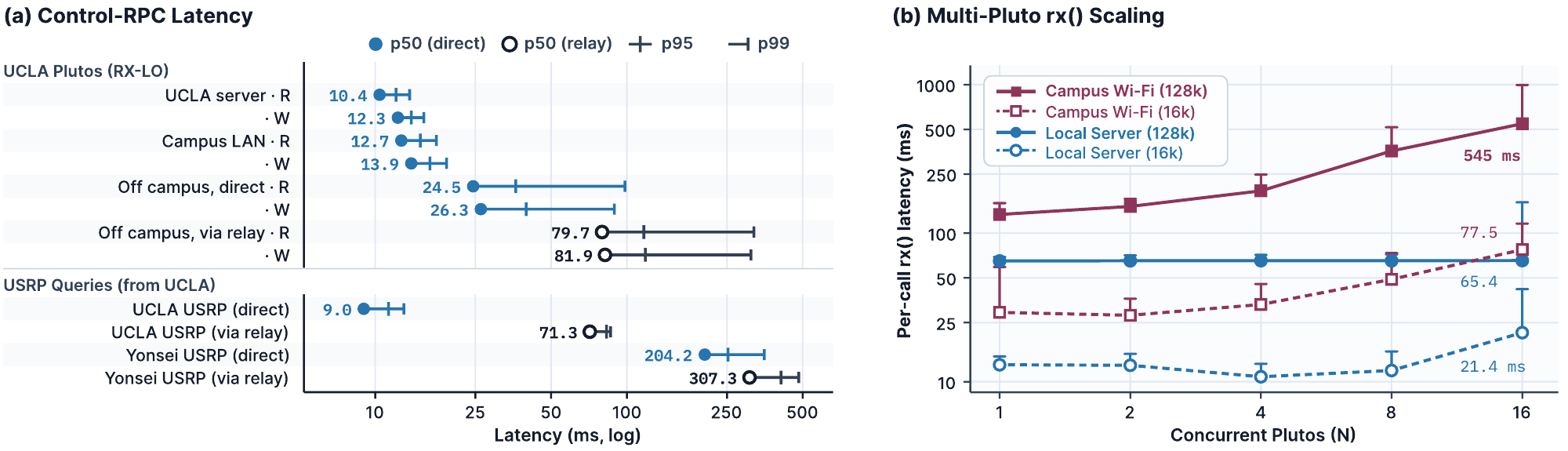}
\caption{Latency and multi-device scaling evaluation: (a)~control-RPC latency quantiles (\texttt{p50}, \texttt{p95}, \texttt{p99}) for UCLA Pluto \texttt{RX-LO} reads/writes (\texttt{R}/\texttt{W}) and UCLA/Yonsei USRP queries over direct and relayed paths; (b)~per-call \texttt{rx()} latency (\texttt{p50} curves, \texttt{p95} whiskers) across $N=1$--$16$ concurrent Plutos at 2~MS/s for 16k- and 128k-sample 16-bit complex buffers from a local server versus campus Wi-Fi.}
\label{fig:eval-plots}
\end{figure*}

Routing device commands over a network introduces round-trip and framing latency that determines where local scripting remains practical versus where workloads should move server-side.
As shown in Fig.~\ref{fig:eval-plots}a, direct connections to the UCLA deployment achieve median control latencies of 9.0~ms for on-campus USRP queries, 10.4--13.9~ms for server-local and campus-LAN Pluto \texttt{RX-LO} calls, and 24.5--26.3~ms from off-campus clients.
Routing on-campus USRP and off-campus Pluto requests through the RemoteRF Global VPS relay raises median latency to 71.3~ms and 79.7--81.9~ms, respectively, pushing off-campus \texttt{p99} tails past 300~ms.
Although the VPS sits only 10--15~ms away from UCLA, relaying adds an extra hop and tunnel framing---showing that relay overhead, rather than geographic distance, dominates the penalty and why bypassing the VPS matters even regionally.
Across the transpacific link between UCLA and Yonsei University, direct NAT-punched QUIC similarly cuts median USRP control latency by 34\% relative to the relay---from 307.3~ms down to 204.2~ms---and tightens \texttt{p95}/\texttt{p99} tails from 410.2/484.8~ms to 252.3/351.6~ms.

To separate server overhead from client network limits under multi-device load, we measure per-call \texttt{rx()} latency across $N=1$ to $16$ Plutos operating concurrently at 2~MS/s in Fig.~\ref{fig:eval-plots}b.
Over local gRPC on the server, median latency stays nearly flat across all 16 radios, reaching 21.4~ms for 16k-sample buffers and holding at 65.4~ms for 128k-sample buffers (dominated by the 64~ms hardware capture time) at $N=16$, for 28.4~MS/s aggregate throughput.
When a single client drives the same radios over campus Wi-Fi QUIC, every capture completes without error, while median latency rises at $N=8$--$16$ (to 77.5~ms for 16k and 545~ms for 128k at $N=16$) once single-client Wi-Fi and framing throughput saturates around 3.3--3.7~MS/s.
Thus, the central server scales cleanly across concurrent radios, whereas client-side sample streaming is bounded by single-client Wi-Fi and framing throughput---directly motivating the server-side wrappers and server-local execution of Section~\ref{subsec:async}.

\subsection{Stateful USRP Streaming and 5G~NR OAI Validation} \label{subsec:usrp-oai-eval}

Finally, we validate stateful USRP streaming and supervised 5G~NR OAI execution from Sections~\ref{subsec:usrp} and~\ref{subsec:async} on server-attached USRP~2901 radios.
In 20~s continuous receive tests via mirrored \texttt{MultiUSRP} and \texttt{RxStreamer} handles, the system sustained overflow-free streaming over USB~2.0 up to 0.50~MS/s for 32-bit float complex samples and 0.75~MS/s for 16-bit integer complex samples, with the server-side FIFO buffer absorbing network jitter.
Sustained throughput in this configuration was bounded by the USB~2.0 link and 4~MiB per-frame transport cap rather than handle overhead, allowing higher rates over USB~3.0 and Ethernet links.
We also ran three end-to-end 5G~NR OAI trials over direct connections using two server-attached USRP~2901 radios configured as a base station and user equipment.
In every run, the base station initialized in roughly 13~s, the user equipment attached in about 16~s, and over-the-air connectivity checks passed.
Stopping each session terminated the process group and restored standard UHD access within 10--11~s, allowing normal USRP queries ($\approx$10~ms) to resume right afterward and confirming that persistent 5G stacks and interactive UHD users can share radios cleanly across consecutive sessions.

\section{Conclusion and Future Work} \label{sec:conclusion}

This paper presented the system architecture and evaluation of the open-source RemoteRF platform (\texttt{remoterf.net}).
Decoupling local scripts from server-side driver execution lets users run Python workflows locally while each lab retains control over reservations, permissions, and server-enforced device lockouts.
Remote handle mirroring, custom wrappers, and supervised background processes extend this design across single-buffer transfers, continuous USRP streaming, and 5G~NR OAI networks.
Evaluations across over 30 devices at UCLA and a transpacific link over RemoteRF Global demonstrated sub-15~ms on-campus control, a 34\% latency reduction via direct links, and near-constant server latency across concurrent radios.
Ongoing work targets distributed time, frequency, and phase synchronization via GPS-disciplined oscillators and over-the-air calibration for coherent multi-node communication and sensing.
More broadly, we aim to expand RemoteRF Global with partner institutions for site-specific wireless research, digital twins, and reproducible over-the-air benchmarking.

\newcommand{\BIBdecl}{\setlength{\itemsep}{0pt plus 0.3pt}\setlength{\parsep}{0pt}\setlength{\parskip}{0pt}}

\end{document}